\documentclass{article}

\usepackage{amsmath,amssymb,amsthm}
\usepackage{booktabs}
\usepackage{array}
\usepackage{enumitem}
\setlist[itemize]{leftmargin=*}
\usepackage{geometry}
\usepackage[bottom]{footmisc}
\usepackage{xurl}
\usepackage{cite}
\usepackage{hyperref}
\usepackage{zref-clever}
\zcsetup{cap}

\newtheorem{thm}{Theorem}[section]
\newtheorem*{liwansieve}{Theorem}
\newtheorem{prop}[thm]{Proposition}
\newtheorem{cor}[thm]{Corollary}
\newtheorem{lemma}[thm]{Lemma}

\newtheorem{rk}[thm]{Remark}

\AddToHook{env/thm/begin}{\zcsetup{countertype={thm=theorem}}}
\AddToHook{env/prop/begin}{\zcsetup{countertype={thm=proposition}}}
\AddToHook{env/cor/begin}{\zcsetup{countertype={thm=corollary}}}
\AddToHook{env/lemma/begin}{\zcsetup{countertype={thm=lemma}}}
\AddToHook{env/ex/begin}{\zcsetup{countertype={thm=example}}}
\AddToHook{env/rk/begin}{\zcsetup{countertype={thm=remark}}}
\AddToHook{env/Def/begin}{\zcsetup{countertype={thm=definition}}}

\newcommand{\Fq}{\mathbb{F}_q}

\newcommand{\GRL}{\mathrm{GRL}}
\providecommand{\coloneqq}{\mathrel{\mathop{:}\!=}}
\begin{document}

\title{The second and third moment subset sums over finite fields with applications to coding theory}
\author{Qi~Liu$^{1}$, Xuefei~Wu$^{1}$, and Haiyan~Zhou$^{1*}$%
	\thanks{$^{1}$School of Mathematical Sciences, Nanjing Normal University, Nanjing 210023, China. (E-mails: QiLiu67@aliyun.com; 240901020@njnu.edu.cn; zhouhy@njnu.edu.cn.)}%
	\thanks{$^{*}$Corresponding author: Haiyan~Zhou.}%
	\thanks{This paper is supported by the National Natural Science Foundation of China under Grant Nos. 12441105 and 12471493, and Postgraduate Research \& Practice Innovation Program of Jiangsu Province No. 26CXJH3071.}%
}

\date{}
\makeatletter
\begingroup
\renewcommand{\@fnsymbol}[1]{}
\maketitle
\endgroup
\makeatother

\begin{abstract}
We establish explicit uniform solvability ranges for the second- and
third-moment subset-sum problems over a finite field $\Fq$ of
characteristic at least five. For $q\geq 13$ and all $4\leq k\leq q-4$,
every prescribed pair of the first two power sums is realized by a
$k$-subset of $\Fq$. For $q\geq 19$ and all $6\leq k\leq q-6$, every
prescribed triple of the first three power sums is realized by a
$k$-subset of $\Fq$. As applications, we rule out deep holes of specified
forms for twisted Reed--Solomon codes, extended subcodes of generalized
Reed--Solomon codes, and a class of twisted generalized Reed--Solomon
codes. We also show that certain twisted generalized Reed--Solomon codes
are almost MDS and that certain generalized Roth--Lempel codes are not
MDS.
\end{abstract}



\section{Introduction}

Let $q$ be a power of a prime $p$, and let $D$ be a subset of the
finite field $\Fq$. For a $k$-subset $I\subseteq D$, let
its $j$th power sum be
\[
 p_j(I)\coloneqq \sum_{x\in I}x^j.
\]
For $0\leq k\leq |D|$ and $\mathbf b=(b_1,\ldots,b_m)\in\Fq^m$, we define
\[
 N_k(D,\mathbf b,m)
 \coloneqq \#\{I\subseteq D: |I|=k,\ p_j(I)=b_j\ (1\leq j\leq m)\}.
\]
The $m$-th moment $k$-subset sum problem ($m$-th moment $k$-SSP) is to
determine whether $N_k(D,\mathbf b,m)$ is positive for a given target
$\mathbf b$.

When $m=1$, this is the classical $k$-subset sum problem ($k$-SSP),
which has been widely studied. Li and Wan \cite{LiWan_2008} obtained
exact formulas for $N_k(\Fq,b,1)$ and $N_k(\Fq^\times,b,1)$, and applied
their results to the deep-hole problem for Reed--Solomon codes. Pavone
\cite{Pavone_2021} later gave another proof of these formulas. For
structured subsets $D$,
Wang and Nguyen \cite{Wang_2018} and Choe and Choe \cite{Choe_2019} gave
sufficient conditions for solvability in odd and even characteristic,
respectively. Ding and Zhou \cite{DingZhou_2019,DingZhou_2023} obtained
asymptotic counts over Galois rings. Another extension is to sum
polynomial values instead of the elements themselves, as in the work
of Li and Wan \cite{Li_2018}.

For higher moments, Gandikota, Ghazi, and Grigorescu
\cite{Gandikota_2015,Gandikota_2018} showed that the second-moment $k$-SSP
is NP-hard for general subsets $D$ of large prime fields.
For $D=\Fq$ and $m=2$, Zhou, Wang, and Wang
\cite[Theorem~4.1]{ZhouWangWang_2017} gave an exact formula for
$N_k(\Fq,(0,0),2)$ when $q$ is an odd square.
Nguyen \cite{Nguyen_2019} studied the positivity
of $N_k(\mathbb F_p,(0,0),2)$ over prime fields, and Zhang, Zheng,
Wang, and Yuan \cite{Zhang_2027} obtained explicit formulas for
$N_k(\Fq,(b,b^2),2)$.

Like the classical $k$-SSP, higher-moment subset-sum problems arise in
coding theory. They are related to bounded-distance decoding for
Reed--Solomon codes \cite[Lemma~2.1]{Gandikota_2018}, as well as to
minimum-distance criteria and deep-hole problems for evaluation codes
(see Section~\ref{sec:applications}). In cryptography, Kiayias and Yung
\cite{KiayiasYung_2008} formulated a hardness assumption related to
Reed--Solomon decoding.

In many coding applications, the question is whether a subset with the
required moments exists, not how many such subsets there are. Even for
a fixed target, an exact formula involving binomial coefficients and
character sums may not show directly for which values of $q$ and $k$
the count is positive. Different coding problems and code families give
rise to different targets in the classical $k$-SSP and its second- and
third-moment variants.
In this paper, for $m\in\{2,3\}$, we seek ranges of $q$ and $k$ for which
$N_k(\Fq,\mathbf b,m)>0$ for every $\mathbf b\in\Fq^m$.

The same question has also been studied for general $m$.
For $p>m$, Li and Wan \cite[Theorem~5.3]{Li_2010} gave sufficient
conditions under which $N_k(\Fq,\mathbf b,m)>0$ for every
$\mathbf b\in\Fq^m$.
For $p>m$, Lai, Marino, Robinson, and Wan
\cite[Theorems~9 and~10]{Lai_2020} gave sufficient conditions for the
$m$-th moment $k$-SSP to be solvable for every target in two ranges of
$k$. Their results apply to images of monomials or Dickson polynomials.
Gottig, P\'erez, and Privitelli \cite[Theorem~1.4]{Gottig_2024} showed
that every target vector is attained over $\Fq$ in a range that allows
$m$ to grow linearly with $k$.

For $p\geq5$ and $m\in\{2,3\}$, we prove uniform positivity throughout
the interval $2m\leq k\leq q-2m$, subject to the field-size bounds below.
More precisely, Theorems~\ref{2Fq} and~\ref{3Fq} give the following:
\[
\begin{array}{lll}
 N_k(\Fq,\mathbf b,2)>0 & \text{for every }\mathbf b\in\Fq^2
    & (q\geq 13,\ 4\leq k\leq q-4),\\[2pt]
 N_k(\Fq,\mathbf b,3)>0 & \text{for every }\mathbf b\in\Fq^3
    & (q\geq 19,\ 6\leq k\leq q-6).
\end{array}
\]
In each statement, the lower bound on $q$ is sharp for the stated
range of $k$, and the range of $k$ cannot be extended at either end
under the stated bound on $q$ (see Remarks~\ref{rk:sharp-two}
and~\ref{rk:sharp-three}).

Table~\ref{tab:intro-comparison} compares sufficient conditions for
$N_k(\Fq,\mathbf b,m)>0$ for every $\mathbf b\in\Fq^m$. The comparison
is restricted to the full field $D=\Fq$, with $p\geq5$ and $2\leq m<p$.

\begin{table}[htbp]
\centering
\caption{Sufficient conditions for uniform positivity.}
\label{tab:intro-comparison}
\small
\setlength{\tabcolsep}{4pt}
\renewcommand{\arraystretch}{1.24}
\begin{tabular}{@{}ll@{}}
\toprule
Source & Conditions \\
\midrule
Li--Wan \cite[Thm.~5.3]{Li_2010}
  & $m<\epsilon\sqrt{k},\quad 4\epsilon^2(\ln q)^2<k\leq c_\epsilon q$ \\
Lai et al.\ \cite[Thm.~9]{Lai_2020}
  & $q>[2(m+1)]^6,\quad 3m+2\leq k<q^{5/12}$ \\
Lai et al.\ \cite[Thm.~10]{Lai_2020}
  & $(m+1)\sqrt q\leq 0.013q,\quad \lceil 6m\ln q\rceil\leq k\leq\lfloor q/2\rfloor$ \\
Gottig et al.\ \cite[Thm.~1.4]{Gottig_2024}
  & $50m+25\leq k\leq q^{0.24}$ \\
\midrule
Our results & $m=2,\quad q\geq 13,\quad 4\leq k\leq q-4$ \\
& $m=3,\quad q\geq 19,\quad 6\leq k\leq q-6$ \\
\bottomrule
\end{tabular}
\par\smallskip
\begin{minipage}{0.97\linewidth}
\footnotesize
In the first row, $\epsilon>0$ is fixed and $c_\epsilon>0$ depends on
$\epsilon$.
\end{minipage}
\end{table}

Since $\Fq^\times$ is cyclic, we have $\sum_{x\in\Fq}x^j=0$ for
$1\leq j<q-1$. Hence, taking complements gives, for $m<q-1$,
\[
 N_{q-k}(\Fq,-\mathbf b,m)=N_k(\Fq,\mathbf b,m).
\]
In the proofs, we may therefore assume $k\leq q/2$ by taking
complements.

\begin{figure}[!ht]
\centering
\small
\setlength{\unitlength}{0.0025\linewidth}
\begin{picture}(400,98)
  \put(46,78){\makebox(0,0){Second-moment problem}}
  \put(46,65){\makebox(0,0){$q\geq49$}}
  \put(107,72){\vector(1,0){276}}
  \put(394,72){\makebox(0,0){$k$}}
  \put(107,69){\line(0,1){6}}
  \put(229,69){\line(0,1){6}}
  \put(365,69){\line(0,1){6}}
  \put(168,77){\makebox(0,0)[b]{$\overbrace{\rule{120\unitlength}{0pt}}$}}
  \put(168,90){\makebox(0,0){Quadratic-form solution count}}
  \put(297,77){\makebox(0,0)[b]{$\overbrace{\rule{134\unitlength}{0pt}}$}}
  \put(297,90){\makebox(0,0){Li--Wan sieve}}
  \put(107,62){\makebox(0,0){$4$}}
  \put(229,62){\makebox(0,0){$\lceil(q+11)/6\rceil$}}
  \put(365,62){\makebox(0,0){$\lfloor q/2\rfloor$}}
  \put(46,28){\makebox(0,0){Third-moment problem}}
  \put(46,15){\makebox(0,0){$q\geq179$}}
  \put(107,22){\vector(1,0){276}}
  \put(394,22){\makebox(0,0){$k$}}
  \put(107,19){\line(0,1){6}}
  \put(193,19){\line(0,1){6}}
  \put(279,19){\line(0,1){6}}
  \put(365,19){\line(0,1){6}}
  \put(150,27){\makebox(0,0)[b]{$\overbrace{\rule{84\unitlength}{0pt}}$}}
  \put(150,40){\makebox(0,0){Direct construction}}
  \put(236,27){\makebox(0,0)[b]{$\overbrace{\rule{84\unitlength}{0pt}}$}}
  \put(236,40){\makebox(0,0){Brun's sieve}}
  \put(322,27){\makebox(0,0)[b]{$\overbrace{\rule{84\unitlength}{0pt}}$}}
  \put(322,40){\makebox(0,0){Li--Wan sieve}}
  \put(107,11){\makebox(0,0){$6$}}
  \put(193,11){\makebox(0,0){$11$}}
  \put(279,11){\makebox(0,0){$\left\lceil(1+\sqrt{8q+1})/2\right\rceil$}}
  \put(365,11){\makebox(0,0){$\lfloor q/2\rfloor$}}
\end{picture}
\caption{Proof outline.}
\label{fig:proof-ranges}
\end{figure}
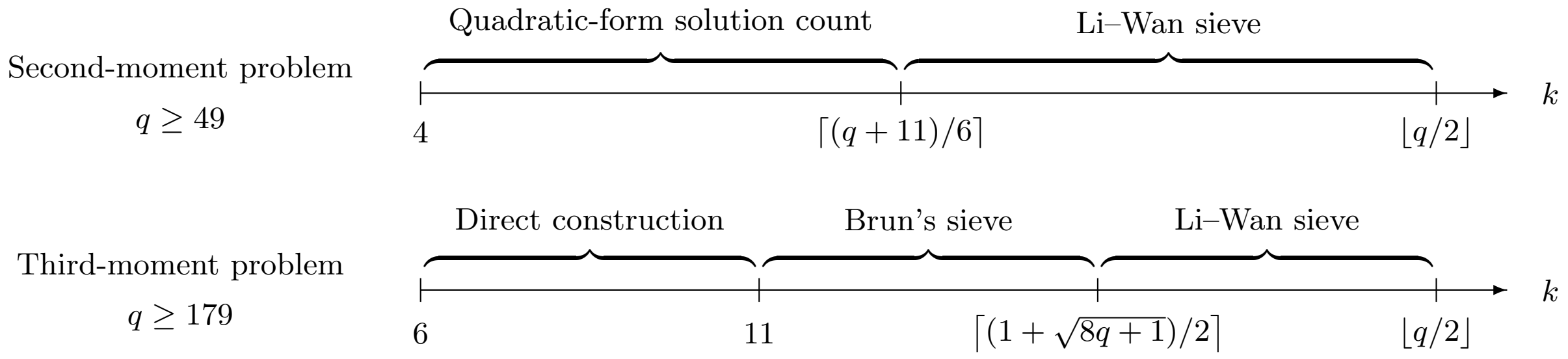

\ifdim\dimexpr\pagegoal-\pagetotal\relax<.30\textheight\newpage\fi
We construct the required subsets for small $k$ and use sieve estimates
for larger $k$, as shown in Figure~\ref{fig:proof-ranges}.
Each interior tick marks the start of the range to its right.
Some cases are treated separately.

Since the main theorems hold for every target vector, they ensure that
subsets exist with the elementary symmetric functions required by the
code parameters or by a received word. In Section~\ref{sec:applications},
we rule out deep holes of specified forms for twisted Reed--Solomon
codes, extended subcodes of generalized Reed--Solomon codes, and a
class of twisted generalized Reed--Solomon codes. We also use MDS
criteria to obtain AMDS results for twisted generalized Reed--Solomon
codes and show that certain generalized Roth--Lempel codes are not MDS.

\section{Preliminaries}\label{sec:preliminaries}

\subsection{Notation and auxiliary results}

Let \(q\) be a power of a prime \(p\geq5\), and let \(\Fq\) be the finite field with
\(q\) elements. For a subset \(D\subseteq\Fq\), an integer
\(1\leq k\leq |D|\), an integer \(m\geq1\), and
\(\mathbf{b}=(b_1,\ldots,b_m)\in\Fq^m\), let
\[
	M _{k} (D, \mathbf{b}, m )  \coloneqq \# \left\{ \mathbf{x}=(x_1,\cdots ,x _{k}) \in D ^{k} : p_j(\mathbf{x}) = b_j, 1\leq j \leq m, x _{i_1} \neq  x _{i_2}, \forall 1 \leq i_1 < i_2\leq k \right\},
\]
where \(p_j(\mathbf{x})\coloneqq \sum_{i=1}^{k}x_i^j\).
For a subset \(I\subseteq\Fq\), let \(\sigma_j(I)\) denote the \(j\)th
elementary symmetric function of its elements. When \(I\) is clear, we
omit it from \(p_j(I)\) and \(\sigma_j(I)\).
For a formal power series \(G(z)=\sum_{n\ge0}g_nz^n\) in the indeterminate \(z\),
we define \([z^k]G(z)\coloneqq g_k\) for \(k\ge0\).
For \(u\in\mathbb R\), let \(\binom{u}{0}\coloneqq1\) and
\(\binom{u}{k}\coloneqq u(u-1)\cdots(u-k+1)/k!\) for integers \(k\ge1\).

To study the second-moment subset-sum problem for small values of
\(k\), we first recall the following result on the number of solutions
of a quadratic equation over \(\Fq\).

\begin{lemma}\label{quadratic}\cite[Theorem 6.26, Theorem 6.27]{Lidl_1996}
	Let $v : \mathbb{F}_q \to \mathbb{Z}$ be the function defined by
	$$
		v(b) \coloneqq
		\begin{cases}
			-1,      & \text{if } b \ne 0, \\
			(q - 1), & \text{if } b = 0.
		\end{cases}
	$$

	Let $Q(x_1, \dots, x_n)$ be a nondegenerate quadratic form over $\mathbb{F}_q$, and assume that $q$ is odd. For $b \in \mathbb{F}_q$, let $N(Q(x_1, \dots, x_n) = b)$ be the number of solutions to $Q(x_1, \dots, x_n) = b$. Then, we have that
	\[
		N(Q(x_1, \dots, x_n) = b) =
		\begin{cases}
			q^{n-1} + v(b)\, q^{\frac{n-2}{2}} \eta\!\left((-1)^{\frac{n}{2}} \det Q\right)
			 & \text{ if } n \text{ is even}, \\[6pt]
			q^{n-1} + q^{\frac{n-1}{2}} \eta\!\left((-1)^{\frac{n-1}{2}} b \det Q\right)
			 & \text{ if } n \text{ is odd},
		\end{cases}
	\]
	where $\eta$ is the quadratic character of $\mathbb{F}_q$.
\end{lemma}

Let \(\psi\) be a nontrivial additive character of \(\Fq\). For \(u\in\Fq\),
we have
\[
 \frac{1}{q}\sum_{c\in\Fq}\psi(cu)
 =\begin{cases}
   1,&\text{if }u=0,\\
   0,&\text{if }u\ne0.
 \end{cases}
\]

We use both additive and multiplicative forms of the Weil bound. Further
background on character sums over finite fields can be found in
\cite{Lidl_1996,Wan_2016}.

\begin{thm}[Weil bound]\cite{Weil1948}\label{weil}
	Let $f(x) \in \mathbb{F}_q[x]$ be a polynomial of degree $m$, where $(p,m) = 1$ and $\psi$ a non-trivial additive character of $\mathbb{F}_q$. Then

	$$ \left| \sum_{x \in \mathbb{F}_q} \psi(f(x)) \right| \leq (m-1)\sqrt{q}. $$
\end{thm}

\begin{thm}[Multiplicative-character Weil bound]
\cite[Theorem 5.41]{Lidl_1996}\label{multweil}
	Let \(\chi\) be a nontrivial multiplicative character of order \(d\), and
	let \(f\in\Fq[x]\) not be a constant multiple of a \(d\)-th power.  If
	\(f\) has \(r\) distinct roots in its splitting field, then
	\[
		\left|\sum_{x\in\Fq}\chi(f(x))\right|\leq(r-1)\sqrt q.
	\]
\end{thm}

In Case~(i) of the proof of Theorem~\ref{3Fq}, we use the following
elementary form of Brun's sieve \cite{HalberstamRichert_1974} to
exclude solutions with repeated coordinates.

\begin{lemma}\label{elementary_brun_sieve}
	Let \(A\) be a finite set and \(E_1,\ldots,E_n\subseteq A\). Then
	\[
		|A\setminus \bigcup_{r=1}^{n}E_r|
		\geq |A|-\sum_{r=1}^{n}|E_r|.
	\]
\end{lemma}

\subsection{The Li--Wan sieve}\label{subsec:li-wan}

We recall the sieve of Li and Wan \cite{Li_2010} for tuples with distinct coordinates.

Let \(X\) be a subset of \(\Fq^k\), and let
\[
 \overline X\coloneqq \{(x_1,\ldots,x_k)\in X:x_i\ne x_j,\ 1\le i<j\le k\}.
\]
For a complex-valued function \(f\) on \(X\), we define
\[
 F\coloneqq \sum_{\mathbf x\in\overline X}f(\mathbf x).
\]
Let \(S_k\) denote the symmetric group of degree \(k\). For
\(\tau\in S_k\), let
\[
 X_\tau\coloneqq \{(x_1,\ldots,x_k)\in X:x_i=x_j
     \text{ if }i,j\text{ belong to the same cycle of }\tau\},
\]
and let
\[
 F_\tau\coloneqq \sum_{\mathbf x\in X_\tau} f(\mathbf x).
\]
The set \(X\) is called symmetric if it is invariant under permutations
of the coordinates. A function \(f\) on a symmetric set \(X\) is called
normal if \(F_\tau=F_{\tau'}\) for any two conjugate permutations
\(\tau,\tau'\in S_k\) \cite[Definition~2.7]{Li_2010}.

For \(\tau\in S_k\) and \(1\le i\le k\), let \(a_i\) be the number of
cycles of length \(i\) in the disjoint cycle decomposition of \(\tau\),
counting fixed points as cycles of length \(1\). We call
\((a_1,\ldots,a_k)\) the cycle type of \(\tau\). Then
\(\sum_{i=1}^k i a_i=k\). By \cite[Eq.~(17)]{Li_2010}, the number
of permutations of this type is
\[
 N(a_1,\ldots,a_k)\coloneqq \frac{k!}{1^{a_1}a_1!\,2^{a_2}a_2!\cdots k^{a_k}a_k!}.
\]
If \(f\) is normal, the common value of \(F_\tau\) for permutations
of this type is denoted by \(F_{(a_1,\ldots,a_k)}\).

\begin{liwansieve}[Li--Wan sieve]\cite[Proposition~2.8, Eq.~(14)]{Li_2010}
If \(f\) is a normal function on a symmetric set \(X\), then
\[
 F=\sum_{\sum i a_i=k}(-1)^{k-\sum a_i}
     N(a_1,\ldots,a_k)F_{(a_1,\ldots,a_k)},
\]
where the sum is over all nonnegative integers \(a_1,\ldots,a_k\)
such that \(\sum_{i=1}^k i a_i=k\).
\end{liwansieve}

For a sequence \(t_1,t_2,\ldots\), let \(C_0\coloneqq 1\) and, for \(k\ge1\), let
\[
 C_k(t_1,\ldots,t_k)
 \coloneqq \sum_{\sum i a_i=k} N(a_1,\ldots,a_k)t_1^{a_1}\cdots t_k^{a_k}.
\]
We shall use the exponential generating function of \(C_k\) given in
\cite[p.~2357, proof of Lemma~3.1, following Eq.~(18)]{Li_2010}.
For a formal variable \(z\), substituting the formula for
\(N(a_1,\ldots,a_k)\) gives
\[
\begin{aligned}
 \sum_{n\ge0}C_n(t_1,\ldots,t_n)\frac{z^n}{n!}
 &=\prod_{i\ge1}\sum_{a_i\ge0}\frac{1}{a_i!}
       \left(\frac{t_i z^i}{i}\right)^{a_i}\\
 &=\exp\left(\sum_{i\ge1}\frac{t_i z^i}{i}\right).
\end{aligned}
\]
Indeed, the terms of degree \(k\) in the product correspond to
\(\sum_i i a_i=k\).

\subsection{A preliminary estimate for the second and third moments}\label{subsec:moment-estimate}

Let \(p\ge5\), \(q\ge13\), \(m\in\{2,3\}\) and \(1\le k\le q/2\).
Each \(k\)-subset has \(k!\) orderings, so
\(M_k(\Fq,\mathbf b,m)=k!\,N_k(\Fq,\mathbf b,m)\).

For a \(k\)-subset \(I\) of \(\Fq\), let
\(\mathbf p(I)\coloneqq(p_1(I),\ldots,p_m(I))\).
Let \(\psi\) be a nontrivial additive character of \(\Fq\) and \(z\)
a formal variable.
For \(\mathbf c=(c_1,\ldots,c_m)\in\Fq^m\), let
\[
 f_{\mathbf c}(X)\coloneqq \sum_{j=1}^m c_j X^j,\qquad
 H_k(\mathbf c)\coloneqq [z^k]\prod_{x\in\Fq}(1+z\psi(f_{\mathbf c}(x))).
\]
Equivalently, \(H_k(\mathbf c)=
\sum_{I\subseteq\Fq,\ |I|=k}\psi(\mathbf c\cdot\mathbf p(I))\).

\begin{lemma}\label{lem:subset-fourier}
\cite[Lemma~3.1]{Li_2018}
For every \(\mathbf b\in\Fq^m\), we have
\begin{equation}\label{eq:subset-fourier}
 q^m N_k(\Fq,\mathbf b,m)
 =\binom qk+
 \sum_{\mathbf c\ne\mathbf 0}\psi(-\mathbf c\cdot\mathbf b)H_k(\mathbf c).
\end{equation}
\end{lemma}

To estimate \(H_k(\mathbf c)\) for \(\mathbf c\in\Fq^m\), we apply
the Li--Wan sieve to the symmetric set \(X\coloneqq\Fq^k\) with
\(f(x_1,\ldots,x_k)\coloneqq\prod_{j=1}^k\psi(f_{\mathbf c}(x_j))\).
Then
\[
 F=\sum_{\mathbf x\in\overline X}f(\mathbf x)
 =k!\sum_{\substack{I\subseteq\Fq\\ |I|=k}}\psi(\mathbf c\cdot\mathbf p(I))
 =k!H_k(\mathbf c).
\]
Let \(\tau\in S_k\) have cycle type \((a_1,\ldots,a_k)\). Summing independently
over the common coordinate on each cycle gives
\[
 F_\tau=\sum_{\mathbf x\in X_\tau}f(\mathbf x)
 =\sum_{\mathbf x\in X_\tau}\prod_{j=1}^k\psi(f_{\mathbf c}(x_j))
 =\prod_{i=1}^k\left(\sum_{x\in\Fq}\psi(i f_{\mathbf c}(x))\right)^{a_i}.
\]
For \(i\ge1\), let
\[
 T_i(\mathbf c)\coloneqq\sum_{x\in\Fq}\psi(i f_{\mathbf c}(x)).
\]
Then \(F_\tau=\prod_{i=1}^k T_i(\mathbf c)^{a_i}\) depends only on the cycle type.
Thus \(f\) is normal and the sieve gives
\[
 k!\,|H_k(\mathbf c)|\le C_k\bigl(|T_1(\mathbf c)|,\ldots,|T_k(\mathbf c)|\bigr).
\]
If \(p\mid i\), then \(T_i(\mathbf c)=q\). For \(p\nmid i\) and
\(\mathbf c\ne\mathbf 0\), \zcref{weil} gives \(|T_i(\mathbf c)|\le(m-1)\sqrt q\).

We use the following form of \cite[Lemma~2.7]{Li_2018}.

\begin{lemma}\label{lem:li-wan-cycle-index}
For a real number \(s\) with \(1\le s\le q\) and a positive integer \(d\),
let \(t_i\coloneqq q\) if \(d\mid i\) and \(t_i\coloneqq s\) otherwise, for \(i\ge1\).
Then
\[
\begin{aligned}
 C_k(t_1,\ldots,t_k)
 &=k!\,[z^k](1-z)^{-s}(1-z^d)^{-(q-s)/d}\\
 &\le k!\,[z^k](1-z)^{-s-(q-s)/d}
   =k!\binom{s+(q-s)/d+k-1}{k}.
\end{aligned}
\]
\end{lemma}

For the inequality, the coefficients of \((1-z)^{-s}\) are nondecreasing
when \(s\ge1\). Replacing \(z^d\) by \(z\) in the second factor pairs each
nonnegative coefficient that contributes to \(z^k\) with a coefficient of
at least the same size in the first factor.

\begin{lemma}\label{lem:cycle-bound}
Let \(B\coloneqq (m-1)\sqrt q\) and
\[
 A\coloneqq \begin{cases} B,& k<p,\\ B+(q-B)/p,& k\ge p,\end{cases}
 \qquad
 R_k(A)\coloneqq \prod_{j=0}^{k-1}\frac{A+j}{q-j}.
\]
For every \(\mathbf c\ne\mathbf 0\),
\[
 |H_k(\mathbf c)|\le [z^k](1-z)^{-B}(1-z^p)^{-(q-B)/p}
 \le \binom qk R_k(A).
\]
The same bound holds with \(A=B+(q-B)/p\) for all \(k\).
\end{lemma}
\begin{proof}
By the Li--Wan sieve and the exponential generating function of \(C_k\) in
Section~\ref{subsec:li-wan},
\[
 |H_k(\mathbf c)|
 \le \frac{C_k\bigl(|T_1(\mathbf c)|,\ldots,|T_k(\mathbf c)|\bigr)}{k!}
 =[z^k]\exp\!\left(\sum_{i\ge1}\frac{|T_i(\mathbf c)|z^i}{i}\right).
\]
If \(p\mid i\), then \(T_i(\mathbf c)=q\). If \(p\nmid i\), the Weil bound
gives \(|T_i(\mathbf c)|\le(m-1)\sqrt q=B\).
Let \(t_i\coloneqq q\) for \(p\mid i\) and \(t_i\coloneqq B\) otherwise.
The exponents have nonnegative coefficients, so the bounds
\(|T_i(\mathbf c)|\le t_i\) pass to the coefficients of the exponential.
Applying \zcref{lem:li-wan-cycle-index} with \(d=p\) and \(s=B\), where
\(1\le B\le q\), gives
\[
\begin{aligned}
 {}[z^k]\exp\!\left(\sum_{i\ge1}\frac{|T_i(\mathbf c)|z^i}{i}\right)
 &\le [z^k]\exp\!\left(\sum_{i\ge1}\frac{t_i z^i}{i}\right)
 =\frac{C_k(t_1,\ldots,t_k)}{k!}\\
 &=[z^k](1-z)^{-B}(1-z^p)^{-(q-B)/p}
 \le\binom{B+(q-B)/p+k-1}{k}.
\end{aligned}
\]
The preceding upper bound holds for all \(k\). We now consider the two cases
in the definition of \(A\). If \(k<p\), only the constant term of
\((1-z^p)^{-(q-B)/p}\) contributes to the coefficient of \(z^k\), so that
coefficient is \(\binom{B+k-1}{k}\) and \(A=B\).
If \(k\ge p\), the preceding upper bound is \(\binom{A+k-1}{k}\) with
\(A=B+(q-B)/p\).
For either choice of \(A\), the definition of \(R_k(A)\) gives
\[
 \binom{A+k-1}{k}
 =\frac{\prod_{j=0}^{k-1}(A+j)}{k!}
 =\binom qk R_k(A).
\]
\end{proof}

The following lemma gives an upper bound for \(R_k(A)\) in terms of
\(R_\ell(A)\) for \(\ell\leq k\leq q/2\).
\begin{lemma}\label{lem:paired-ratio}
Let \(A>0\) and \(1\le\ell\le q/2\). If \(A+\ell+\lfloor q/2\rfloor-1<q\), then for
\(\ell\le k\le q/2\),
\[
 R_k(A)\le R_\ell(A)
 \le\left(\frac{A+(\ell-1)/2}{q-(\ell-1)/2}\right)^\ell .
\]
\end{lemma}
\begin{proof}
Note that
\[
 \frac{R_k(A)}{R_\ell(A)}
 =\prod_{i=\ell}^{k-1}\frac{A+i}{q-i}.
\]
If \(0\le i,2u-i\le k-1\) and \(A+2u<q\), then \(A+u<q-u\), so
\[
 \frac{(A+i)(A+2u-i)}{(q-i)(q-2u+i)}
 =\frac{(A+u)^2-(i-u)^2}{(q-u)^2-(i-u)^2}
 \le\left(\frac{A+u}{q-u}\right)^2.
\]

For the quotient, take \(u=(\ell+k-1)/2\). The map \(i\mapsto2u-i\)
reverses \(\ell,\ldots,k-1\), so
\[
 \left(\frac{R_k(A)}{R_\ell(A)}\right)^2
 =\prod_{i=\ell}^{k-1}\frac{(A+i)(A+2u-i)}{(q-i)(q-2u+i)}.
\]
If \(k-\ell\) is odd, the map fixes the middle index \(u\), so its
factor is squared and counted once after taking the square root.
The hypothesis gives \(A+2u<q\), so each factor on the right is at
most \(1\). Hence \(R_k(A)\le R_\ell(A)\).
For \(R_\ell(A)\), take \(u=(\ell-1)/2\). The same reversal on
\(0,\ldots,\ell-1\) gives the second inequality.
\end{proof}

\section{The second-moment subset-sum problem}\label{sec:second-moment}

Let \(p\geq5\). We first show how to choose a 4-subset of \(\Fq\)
with prescribed first and second power sums while avoiding a given set.

\begin{lemma}\label{lem:four-avoid}
Let \(E\subseteq\Fq\). If \(q>6|E|+13\), then for every
\(a,b\in\Fq\) there is a 4-subset \(S\subseteq\Fq\setminus E\)
with \(p_1(S)=a\) and \(p_2(S)=b\).
\end{lemma}
\begin{proof}
Let
\[
 t(X)\coloneqq b-X^2-\frac{(a-X)^2}{3}
 =-\frac43X^2+\frac{2a}{3}X+b-\frac{a^2}{3}.
\]
Since \(t(X)\) has at most two roots and \(q>|E|+2\), we may choose
\(x\in\Fq\setminus E\) with \(t(x)\ne0\).

Let \(u\coloneqq(a-x)/3\). For an ordered triple
\((x_1,x_2,x_3)\in\Fq^3\) with sum \(a-x\), let
\(y\coloneqq x_1-u\) and \(z\coloneqq x_2-u\). Then
\[
 (x_1,x_2,x_3)=(u+y,u+z,u-y-z),\qquad
 x_1^2+x_2^2+x_3^2=3u^2+2(y^2+yz+z^2).
\]
Thus the triples with sum \(a-x\) and sum of squares \(b-x^2\)
correspond bijectively to the solutions \((y,z)\in\Fq^2\) of
\[
 y^2+yz+z^2=t(x)/2.
\]
By \zcref{quadratic}, there are \(q-\eta(-3)\) such solutions.
Two entries of the triple coincide if and only if \(y=z\),
\(2y+z=0\) or \(y+2z=0\). Each of these three equations excludes
at most two solutions. Since each 3-subset gives six ordered triples,
there are at least \((q-7)/6\) 3-subsets of \(\Fq\) with the required
power sums.

Any two distinct such 3-subsets are disjoint. Indeed, if two such
subsets share an element \(w\), the remaining two elements \(r,s\)
of either subset satisfy
\[
 r+s=a-x-w,\qquad
 2rs=(r+s)^2-(r^2+s^2)=(a-x-w)^2-(b-x^2-w^2).
\]
Thus \(r\) and \(s\) are the two roots of the equation
\[
 T^2-(a-x-w)T+\frac{(a-x-w)^2-(b-x^2-w^2)}{2}=0.
\]
It follows that the two subsets coincide. Hence at most \(|E|+1\)
of these subsets meet \(E\cup\{x\}\). Since \((q-7)/6>|E|+1\), there
exists a 3-subset disjoint from \(E\cup\{x\}\). Adjoining
\(x\) to this subset, we obtain the desired set \(S\).
\end{proof}

\begin{thm}\label{2Fq}
Let \(p\ge5\) and \(q\ge13\). For every \(4\le k\le q-4\) and every
\((a,b)\in\Fq^2\), we have \(N_k(\Fq,(a,b),2)>0\).
Equivalently, every \((u,v)\in\Fq^2\) occurs as
\((\sigma_1(I),\sigma_2(I))\) for a \(k\)-subset \(I\) of \(\Fq\).
\end{thm}
\begin{proof}
The equivalence follows from \(2\sigma_2=p_1^2-p_2\).
Since \(\sum_{x\in\Fq}x^j=0\) for \(j=1,2\), by taking complements,
it suffices to show that \(N_k(\Fq,(a,b),2)>0\) for
\(4\le k\le\lfloor q/2\rfloor\).

\smallskip
\noindent\textbf{Case (i).} \(4\le k<\lceil(q+11)/6\rceil\).
Let \(E\) be any \((k-4)\)-subset of \(\Fq\). Since
\(6|E|+13=6k-11<q\), by \zcref{lem:four-avoid} there is a 4-subset
\(S\) of \(\Fq\setminus E\) with \(p_1(S)=a-p_1(E)\) and
\(p_2(S)=b-p_2(E)\). Then \(E\cup S\) is the desired \(k\)-subset.

\smallskip
\noindent\textbf{Case (ii).} \(\lceil(q+11)/6\rceil\le k\le\lfloor q/2\rfloor\).
We consider four subcases.

\smallskip
\noindent\textbf{(a)} \(q=p\ge17\).
Here \(5\le k\le\lfloor q/2\rfloor<p\). In equation~\eqref{eq:subset-fourier}, let \(m=2\),
\(\mathbf b=(a,b)\) and \(\mathbf c=(s,t)\), so that
\(f_{\mathbf c}(X)=sX+tX^2\).
If \(s\ne0\), then \(T_i((s,0))=\sum_{x\in\Fq}\psi(isx)=0\)
for \(1\le i\le k<p\) by additive orthogonality. Thus the bound in
Section~\ref{subsec:moment-estimate} gives
\(k!\,|H_k((s,0))|\le C_k(0,\ldots,0)=0\). For \(t\ne0\), completing the square gives
\[
\begin{aligned}
 H_k((s,t))
 &=\sum_{|I|=k}\psi\Bigl({\textstyle\sum_{x\in I}}(sx+tx^2)\Bigr)
 =\sum_{|I|=k}\psi\Bigl(t{\textstyle\sum_{x\in I}}
       (x+\tfrac{s}{2t})^2-\tfrac{ks^2}{4t}\Bigr)\\
 &=\psi\Bigl(-\tfrac{ks^2}{4t}\Bigr)
   \sum_{|J|=k}\psi\Bigl(t{\textstyle\sum_{y\in J}}y^2\Bigr)
 =\psi\Bigl(-\tfrac{ks^2}{4t}\Bigr)H_k((0,t)),
\end{aligned}
\]
where the translation \(I\mapsto J=I+s/(2t)\) permutes the \(k\)-subsets of \(\Fq\).
Equation~\eqref{eq:subset-fourier} now gives
\[
\begin{aligned}
 \Bigl|q^2 N_k(\Fq,(a,b),2)-\binom qk\Bigr|
 &=\Bigl|\sum\nolimits_{t\in\Fq^\times}\sum\nolimits_{s\in\Fq}\psi(-as-bt)H_k((s,t))\Bigr|\\
 &=\Bigl|\sum\nolimits_{t\in\Fq^\times}\psi(-bt)H_k((0,t))
   \sum\nolimits_{s\in\Fq}\psi\bigl(-as-\tfrac{ks^2}{4t}\bigr)\Bigr|\\
 &\le\sqrt q\sum\nolimits_{t\in\Fq^\times}|H_k((0,t))|
 \le\binom qk(q-1)\sqrt q\,R_k(\sqrt q).
\end{aligned}
\]
The first inequality uses the Weil bound (\zcref{weil}) for the inner sum
over \(s\). The second uses \zcref{lem:cycle-bound} with \(A=B=\sqrt q\), since \(k<p\).
To apply \zcref{lem:paired-ratio} with \(\ell=5\), we need
\(\sqrt q+4+(q-1)/2<q\), or equivalently \((\sqrt q-1)^2>8\).
This gives \(q>9+4\sqrt2\), which for prime \(q\) means \(q\ge17\).
Since \(\sqrt q\ge4\), we have \(q-2\ge q-3\ge3\sqrt q\), so
\[
\begin{aligned}
 \frac{\sqrt q+1}{\sqrt q-2}
 &=1+\frac{3}{\sqrt q-2}\le1+\frac32=\frac52,\\
 \frac{\sqrt q+3}{q-3}
 &\le\frac13\left(1+\frac3{\sqrt q}\right)
  \le\frac13\left(1+\frac34\right)=\frac7{12},\\
 \frac{\sqrt q+4}{q-2}
 &\le\frac13\left(1+\frac4{\sqrt q}\right)
  \le\frac13(1+1)=\frac23.
\end{aligned}
\]
Hence
\[
 \begin{gathered}
 (q-1)\sqrt q\,R_k(\sqrt q)
 \le(q-1)\sqrt q\,R_5(\sqrt q)
 =\frac{(\sqrt q+1)(\sqrt q+3)(\sqrt q+4)}{(\sqrt q-2)(q-3)(q-2)}
 \le\frac52\cdot\frac7{12}\cdot\frac23
 =\frac{35}{36}<1,\\
 q^2N_k(\Fq,(a,b),2)
 \ge\binom qk\bigl[1-(q-1)\sqrt q\,R_k(\sqrt q)\bigr]
 \ge \tfrac1{36}\binom qk>0.
 \end{gathered}
\]

\smallskip
\noindent\textbf{(b)} \(q\ge49\) and \(q\) is not prime.
Let \(\ell\coloneqq\lceil(q+11)/6\rceil\). Since \(q\ge p^2\) and
\(p^2+11=6p+(p-3)^2+2>6p\), we have \(k\ge\ell>p\).
Thus \zcref{lem:cycle-bound} gives the bound with
\(A\coloneqq\sqrt q+(q-\sqrt q)/p\).

By \zcref{lem:paired-ratio}, if \(A+\ell+\lfloor q/2\rfloor-1<q\), then
\[
 R_k(A)\le\left(\frac{A+(\ell-1)/2}{q-(\ell-1)/2}\right)^\ell
 =\left(\frac{A/q+(\ell-1)/(2q)}{1-(\ell-1)/(2q)}\right)^\ell.
\]
To check this condition and estimate the right-hand side, we use the
following bounds. First,
\[
 \frac Aq=\frac1p+\frac{1-1/p}{\sqrt q}\le\frac27 .
\]
In fact, if \(p\ge7\), then \(\sqrt q\ge7\); if \(p=5\), then
\(q\ge125\) and \(\sqrt q>10\). Moreover,
\[
 \frac{\ell-1}q<\frac{q+11}{6q}\le\frac{10}{49},
 \qquad \frac Aq+\frac{\ell-1}q+\frac12<\frac27+\frac{10}{49}+\frac12<1.
\]
Hence \(A+\ell+\lfloor q/2\rfloor-1<q\). By \zcref{lem:paired-ratio},
\[
 R_k(A)\le\left(\frac{2/7+5/49}{1-5/49}\right)^\ell
 =\left(\frac{19}{44}\right)^\ell<\left(\frac9{20}\right)^\ell .
\]
Since \(q\le6\ell-11\) and \(\ell\ge10\),
\[
 (q^2-1)R_k(A)<(6\ell-11)^2(9/20)^\ell<1.
\]
The expression \((6\ell-11)^2(9/20)^\ell\) is less than \(1\) at \(\ell=10\)
and decreases thereafter because the ratio of successive terms is at most
\((55/49)^2(9/20)<1\). By equation~\eqref{eq:subset-fourier} and
\zcref{lem:cycle-bound},
\[
 q^2N_k(\Fq,(a,b),2)
 \ge \binom qk-\sum\nolimits_{\mathbf c\in\Fq^2\setminus\{\mathbf 0\}}|H_k(\mathbf c)|
 \ge \binom qk\bigl[1-(q^2-1)R_k(A)\bigr]>0.
\]

\smallskip
\noindent\textbf{(c)} \(q=25\).
For \(6\le k\le12\), the coefficient \([z^k](1-z)^{-5}(1-z^5)^{-4}\)
is denoted by \(D_k\). Expanding the product gives
\[
 D_k=\binom{k+4}4+4\binom{k-1}4+10\binom{k-6}4,
\]
where \(\binom r4=0\) for \(0\le r<4\). By \zcref{lem:cycle-bound},
\(|H_k(\mathbf c)|\le D_k\) for \(\mathbf c\ne\mathbf 0\).
A direct calculation gives
{\small\setlength{\arraycolsep}{3pt}
\[
\begin{array}{c|rrrrrrr}
 k&6&7&8&9&10&11&12\\ \hline
 D_k&230&390&635&995&1515&2255&3290\\
 \binom{25}k-624D_k&33580&237340&685335&1422095&2323400&3050280&3147340
\end{array}
\]}
Thus equation~\eqref{eq:subset-fourier} gives
\[
 625N_k(\mathbb F_{25},(a,b),2)
 \ge\binom{25}k-\sum\nolimits_{\mathbf c\in\mathbb F_{25}^2\setminus\{\mathbf 0\}}|H_k(\mathbf c)|
 \ge\binom{25}k-624D_k>0.
\]

\smallskip
\noindent\textbf{(d)} \(q=13\).
For each \(k\in\{4,5,6\}\), exhaustive enumeration of the \(k\)-subsets
\(I\) of \(\mathbb F_{13}\) gives all \(169\) pairs in \(\mathbb F_{13}^2\)
as \((p_1(I),p_2(I))\).
The enumeration can be reproduced using the code in~\cite{MC_verification}.
This proves the theorem.
\end{proof}

\begin{rk}\label{rk:sharp-two}
Neither \(q\ge13\) nor \(4\le k\le q-4\) in \zcref{2Fq}
can be weakened in general.

For \(q=11\), consider the system
\[
 x_1+x_2+x_3+x_4=0,\qquad x_1^2+x_2^2+x_3^2+x_4^2=0.
\]
Eliminating \(x_4\) gives a ternary quadratic form of determinant
\(4\ne0\). By \zcref{quadratic}, the system has \(11^2-1\) nonzero
solutions. To count those with \(x_1=x_2\), let \(x_1=x_2=u\)
and \(x_3=v\). Then \(x_4=-2u-v\) and
\[
 2u^2+v^2+(2u+v)^2=0
 \quad\Longleftrightarrow\quad (v+u)^2=9u^2
 \quad\Longleftrightarrow\quad v=2u\ \text{or}\ v=-4u.
\]
For each \(u\ne0\), the remaining two coordinates are \(2u\) and
\(-4u\) in either order. Since \(u,2u,-4u\) are distinct, each
such solution has exactly one pair of equal coordinates. Hence
\[
 4!\,N_4(\mathbb F_{11},(0,0),2)
 =(11^2-1)-\binom42\cdot10\cdot2=0.
\]

For \(k=3\), a 3-subset with both power sums zero must be of the
form \(\{y,z,-y-z\}\), where
\[
 y^2+z^2+(y+z)^2=0
 \quad\Longleftrightarrow\quad (2y+z)^2=-3z^2.
\]
If \(-3\) is a nonsquare, then \(y=z=0\), a contradiction.
In particular, \(-3\) is a nonsquare in \(\mathbb F_{17}\), so by
taking complements we obtain
\[
 N_3(\mathbb F_{17},(0,0),2)=N_{14}(\mathbb F_{17},(0,0),2)=0.
\]
\end{rk}

\section{The third-moment subset-sum problem}\label{sec:third-moment}

We first construct 6-subsets with prescribed first three power sums
that avoid a given set.

\begin{lemma}\label{small 3rd moment}
Let \(p\ge5\), \(q\ge179\), and \(E\subseteq\Fq\) with \(|E|\le4\).
For every \(\mathbf b=(b_1,b_2,b_3)\in\Fq^3\), there is a 6-subset
\(S\subseteq\Fq\setminus E\) with \(p_j(S)=b_j\) for \(j=1,2,3\).
\end{lemma}
\begin{proof}
	Since 6 is invertible, let \(\mu = \frac{b_1}{6}\).  Replacing each
	\(x_i\) by \(x_i-\mu\), it suffices to find a 6-subset
	\(Y\subset\Fq\backslash(-\mu+E)\) with
	\[
		p_1(Y) = 0,\quad p_2(Y) = b_2',\quad p_3(Y) = b_3',
	\]
	where \(b_2' = b_2 - \frac{b_1 ^{2}}{6}\) and \(b_3' = b_3 - \frac{b_1 b_2}{2} + \frac{b_1 ^{3}}{18}\).

	We seek the set \(Y\) in the form
	\[
		Y = \{-\lambda\pm s_1, \pm s_2, \lambda \pm s_3\},
	\]
	where \(\lambda \neq 0\). Then \(p_1(Y) = 0\) automatically. A direct
	calculation gives
	\[
		p_2(Y) = 4\lambda ^{2} +2(s_1 ^{2} +s_2 ^{2}+s_3 ^{2}), \quad p_3(Y) = 6\lambda(s_3 ^{2} -s_1 ^{2}).
	\]
	There are two cases:

\noindent\textbf{Case (i).} If \(b_3'=0\), then we choose \(\lambda \in \Fq ^{*}\) such that \(C:= \frac{b_2'}{2}-2 \lambda ^{2}\neq 0\). This excludes at most two values of \(\lambda\). We have
		      \[
			      s_1 ^{2} = s_3 ^{2}  \triangleq u, \quad s_2 ^{2} = C -2u.
		      \]
		      Then \(p_3(Y) = 0\) and \(p_2(Y) = b_2'\). Let \(G_0\) be the set of \(u\) for which \(u\) and \(C-2u\) are nonzero squares. We claim that
		      \[
			      |G_0| = \frac{q-2-\eta(C)(1+\eta(2))-\eta(-2)}{4}.
		      \]
		      To see this, let
		      \[
			      S = \{x \in \Fq \mid x \text{ is a nonzero square}\}.
		      \]
		      Its indicator function is
		      \[
			      \mathbf{1}_{S}(x) = \frac{1+\eta(x)-\mathbf{1}_{\{0\}}(x)}{2}.
		      \]
		      Hence
		      \[
			      |G_0| = \sum_{u \in \Fq}\mathbf{1}_{S}(u)\mathbf{1}_{S}(C-2u).
		      \]
		      Expanding this expression gives
		      \[
			      |G_0| = \frac14\left(q-2-\eta(C)-\eta\left(\frac C2\right)
			      +\sum_{u\in\Fq}\eta(Cu-2u^2)\right).
		      \]
		      By \cite[Theorem 5.48]{Lidl_1996} and \(C\neq0\),
		      \[
			      \sum  _{u \in \Fq} \eta(Cu -2u ^{2}) = -\eta(-2).
		      \]
		      Since \(\eta(C/2)=\eta(C)\eta(2)\), the claim follows.

		      Next, we need to determine the number of elements in $G_0$ that are forbidden by $E$, subject to the condition that $Y$ is a 6-subset of $\mathbb{F}_q$.
		      For fixed \(e\in-\mu+E\), membership of \(e\) in \(Y\) can exclude
		      only
		      \[
			      u=(e+\lambda)^2,\qquad
			      u=\frac{C-e^2}{2},\qquad
			      u=(e-\lambda)^2.
		      \]
		      Thus \(E\) excludes at most \(3|E|\leq12\) values of \(u\).
		      If \(Y\) is not a 6-subset, then two elements of
		      \(\{-\lambda\pm s_1,\pm s_2,\lambda\pm s_3\}\) coincide, and \(u\)
		      must satisfy one of the following equations:
		      \[
			      (C- 3u-\lambda ^{2}) ^{2} = 4\lambda ^{2}u, \quad \text{or}\quad u = \lambda ^{2}.
		      \]
		      Therefore, at most 3 values of \(u\) are forbidden. Since,
		      \[
			      |G_0| \geq \frac{1}{4}(q-5) > 16.
		      \]
		      We can choose a valid \(u\) and then choose \(s_i\) satisfying
		      \(p_2(Y)=b_2'\) and \(p_3(Y)=b_3'\).
\par\noindent\textbf{Case (ii).} If \(b_3' \neq 0\), we choose \(\lambda \in \Fq ^{*}\) such that
		      \[
			      \frac{b_2'}{2} -2\lambda ^{2} \neq \frac{b_3'}{6\lambda}, \quad \frac{b_2'}{2} -2\lambda ^{2} \neq -\frac{b_3'}{6\lambda}.
		      \]
		      Such \(\lambda\) exists since the two equations are cubic in \(\lambda\); hence, at most 6 values are excluded. Let \(C = \frac{b_2'}{2} -2\lambda ^{2}\), and \(D = \frac{b_3'}{6\lambda}\). By the choice of \(\lambda\), we have \(D\neq 0\), and \(C \neq \pm D\). Writing \(u  = s_1 ^{2}\), we need
		      \[
			      s_1 ^{2} = u, \quad s_2 ^{2} = C-D-2u,\quad  s_3 ^{2} = u+D.
		      \]
		      Let
		      \[
			      G_1 = \{u \in \Fq \mid u, C-D-2u, u+D \text{ are nonzero squares}\}.
		      \]
		      Similar to the previous case, we have
		      \[
			      |G_1| = \sum_{u \in \Fq}\mathbf{1}_{S}(u)\mathbf{1}_{S}(C-D-2u)\mathbf{1}_{S}(u+D).
		      \]
		      Expanding the above expression, we get
		      \begin{align*}
			      |G_1| =
			      \frac18\Bigg(
			       & q+T-4-2\eta(-2)                   \\
			       & -\eta(C-D)-\eta(D)-\eta(D(C-D))   \\
			       & -\eta\left(\frac{C-D}{2}\right)
			      -\eta\left(\frac{C+D}{2}\right)
			      -\eta\left(\frac{C^2-D^2}{4}\right)  \\
			       & -\eta(-D)-\eta(C+D)-\eta(-D(C+D))
			      \Bigg),
		      \end{align*}
		      where \(T=\sum_{u\in\mathbb F_q}
		      \eta(u)\eta(C-D-2u)\eta(u+D)\).  Let
		      \[
			      h(X)=X(C-D-2X)(X+D)
			      =-2X\left(X-\frac{C-D}{2}\right)(X+D).
		      \]
		      Its roots are \(0\), \((C-D)/2\), and \(-D\).  They are pairwise
		      distinct because \(D\neq0\) and \(C\neq\pm D\).  Thus \(h\) is
		      squarefree and is not a constant times a square. Since
		      \(T=\sum_{u\in\Fq}\eta(h(u))\), \zcref{multweil} gives
		      \( |T|\leq2\sqrt q\).  The constant terms and the remaining nine
		      character terms have total absolute value at most \(15\). Therefore
		      \[
			      |G_1| \geq \frac{1}{8} (q - 2\sqrt{q} -15).
		      \]
		      As in the case \(b_3'=0\), the set \(E\) forbids at most
		      \(3|E|\leq12\) values of \(u\).  If \(Y\) is not a 6-subset, then
		      \(u\) must satisfy one of the following equations:
		      \[
			      u = \left(\frac{4\lambda ^{2}D +D ^{2}}{4\lambda D}\right) ^{2} -D  \text{ or } u = \left(\frac{C-D-3u-\lambda ^{2}}{2\lambda}\right) ^{2}, \text{ or } u = \left( \frac{C-2D-\lambda ^{2}-3u}{2\lambda}\right) ^{2} - D .
		      \]
		      Hence, at most 5 values of \(u\) are forbidden. So, two conditions forbid at most 17 \(u\) in \(G_1\). By the assumption \(q>178\), we have
		      \[
			      |G_1| - 17 \geq \frac{1}{8}(q - 2\sqrt{q} - 15) -17> 0.
		      \]
		      Then we can choose a valid \(u\) to get \(s_i\) satisfying \(p_2(Y) = b_2'\) and \(p_3(Y) = b_3'\).
	Combining the two cases above, we complete the proof of the lemma.

\end{proof}

\begin{prop}\label{small 3rd prop}
Let \(p\ge5\) and \(q\ge179\). For every \(6\le k\le10\) and every
\(\mathbf b\in\Fq^3\), there is a \(k\)-subset \(I\subseteq\Fq\) with
\(p_j(I)=b_j\) for \(j=1,2,3\).
\end{prop}
\begin{proof}
Choose a \((k-6)\)-subset \(E\) of \(\Fq\). Since \(k-6\le4\),
\zcref{small 3rd moment} gives a 6-subset \(S\subseteq\Fq\setminus E\)
with \(p_j(S)=b_j-p_j(E)\) for \(j=1,2,3\). Thus \(I=E\cup S\)
has \(k\) elements and \(p_j(I)=p_j(E)+p_j(S)=b_j\).
\end{proof}

Exact computation gives the following result (see~\cite{MC_verification}
for the project repository):
\begin{equation}
 N_k(\Fq,\mathbf b,3)>0
 \quad\text{for every }\mathbf b\in\Fq^3
 \quad\left(19\le q\le178,\quad
 6\le k\le\lfloor q/2\rfloor,\quad p\ge5\right).
 \tag{MC}\label{eq:mc}
\end{equation}
The verification covers \(1{,}550\) pairs \((q,k)\) over \(38\) fields.

\begin{thm}\label{3Fq}
Let \(p\ge5\) and \(q\ge19\). For every \(6\le k\le q-6\) and every
\(\mathbf b\in\Fq^3\), we have \(N_k(\Fq,\mathbf b,3)>0\).
Equivalently, every \((u,v,w)\in\Fq^3\) occurs as
\((\sigma_1(I),\sigma_2(I),\sigma_3(I))\) for a \(k\)-subset \(I\) of \(\Fq\).
\end{thm}
\begin{proof}
The equivalence follows from Newton's identities, since \(2\) and \(3\)
are invertible. For ordered tuples, we use \(M_k=k!\,N_k\).

Since \(\sum_{x\in\Fq}x^j=0\) for \(j=1,2,3\), taking complements
sends the target \(\mathbf b\) to \(-\mathbf b\). It therefore suffices
to consider \(6\le k\le\lfloor q/2\rfloor\). Equation~\eqref{eq:mc}
covers \(19\le q\le178\), and \zcref{small 3rd prop} covers \(6\le k\le10\)
when \(q\ge179\). It remains to consider
\(q\ge179\) and \(11\le k\le\lfloor q/2\rfloor\).
The positive root of \(k(k-1)=2q\) gives the following two ranges.

\smallskip
\noindent\textbf{Case (i).}
\(11\le k<\left\lceil (1+\sqrt{8q+1})/2\right\rceil\).
Let
\[
 \begin{aligned}
 R&\coloneqq\#\left\{(x_1,\ldots,x_k)\in\Fq^k:
    \sum_{i=1}^k x_i^j=b_j,\ j=1,2,3\right\},\\
 R_{12}&\coloneqq\#\left\{(y,x_3,\ldots,x_k)\in\Fq^{k-1}:
    2y^j+\sum_{i=3}^k x_i^j=b_j,\ j=1,2,3\right\}.
 \end{aligned}
\]
The second count fixes \(x_1=x_2=y\). Each pair \(x_i=x_j\)
excludes the same number of solutions, so \zcref{elementary_brun_sieve}
gives
\[
 M_k(\Fq,\mathbf b,3)\ge R-\binom{k}{2}R_{12}.
\]
By additive character orthogonality, with \(T_i\) as in
Section~\ref{subsec:moment-estimate} and \(m=3\), the unrestricted
coordinates give powers of \(T_1\), while the pair \(x_1=x_2\)
gives \(T_2\):
\[
 \begin{aligned}
 q^3R
 &=\sum_{\mathbf c\in\Fq^3}\sum_{(x_1,\ldots,x_k)\in\Fq^k}
 \psi\!\left(\sum_{j=1}^3 c_j\left(\sum_{i=1}^k x_i^j-b_j\right)\right)\\
 &=\sum_{\mathbf c\in\Fq^3}\psi(-\mathbf c\cdot\mathbf b)
 \prod_{i=1}^k\left(\sum_{x_i\in\Fq}\psi(f_{\mathbf c}(x_i))\right)\\
 &=\sum_{\mathbf c\in\Fq^3}\psi(-\mathbf c\cdot\mathbf b)T_1(\mathbf c)^k\\
 &=q^k+\sum_{\mathbf c\in\Fq^3\setminus\{\mathbf0\}}
 \psi(-\mathbf c\cdot\mathbf b)T_1(\mathbf c)^k,\\
 q^3R_{12}
 &=\sum_{\mathbf c\in\Fq^3}\sum_{(y,x_3,\ldots,x_k)\in\Fq^{k-1}}
 \psi\!\left(\sum_{j=1}^3 c_j\left(2y^j+\sum_{i=3}^k x_i^j-b_j\right)\right)\\
 &=\sum_{\mathbf c\in\Fq^3}\psi(-\mathbf c\cdot\mathbf b)
 \left(\sum_{y\in\Fq}\psi(2f_{\mathbf c}(y))\right)
 \prod_{i=3}^k\left(\sum_{x_i\in\Fq}\psi(f_{\mathbf c}(x_i))\right)\\
 &=\sum_{\mathbf c\in\Fq^3}\psi(-\mathbf c\cdot\mathbf b)
 T_2(\mathbf c)T_1(\mathbf c)^{k-2}\\
 &=q^{k-1}+\sum_{\mathbf c\in\Fq^3\setminus\{\mathbf0\}}
 \psi(-\mathbf c\cdot\mathbf b)T_2(\mathbf c)T_1(\mathbf c)^{k-2}.
 \end{aligned}
\]
When \(c_1\ne0\) and \(c_2=c_3=0\), additive character orthogonality gives
\[
 T_1(\mathbf c)=\sum_{x\in\Fq}\psi(c_1x+c_2x^2+c_3x^3)
 =\sum_{x\in\Fq}\psi(c_1x)=0.
\]
Both summands vanish since \(k>2\). For the \(q^3-q\) remaining
vectors \(\mathbf c\in\Fq^3\) with \((c_2,c_3)\ne(0,0)\), the
polynomials \(f_{\mathbf c}\) and \(2f_{\mathbf c}\) have degree 2 or 3.
By \zcref{weil}, \(|T_i(\mathbf c)|\le2\sqrt q\) for \(i=1,2\).
Subtracting the \(\mathbf c=\mathbf0\) contributions and dividing by
\(q^3\) gives
\[
 \begin{aligned}
 |R-q^{k-3}|
 &=q^{-3}\left|\sum_{(c_2,c_3)\ne(0,0)}
     \psi(-\mathbf c\cdot\mathbf b)T_1(\mathbf c)^k\right|\\
 &\le q^{-3}\sum_{(c_2,c_3)\ne(0,0)}|T_1(\mathbf c)|^k\\
 &\le\frac{q^3-q}{q^3}(2\sqrt q)^k
   =(1-q^{-2})\,2^kq^{k/2}.
 \end{aligned}
\]
Similarly,
\[
 \begin{aligned}
 |R_{12}-q^{k-4}|
 &=q^{-3}\left|\sum_{(c_2,c_3)\ne(0,0)}
     \psi(-\mathbf c\cdot\mathbf b)T_2(\mathbf c)T_1(\mathbf c)^{k-2}\right|\\
 &\le q^{-3}\sum_{(c_2,c_3)\ne(0,0)}
     |T_2(\mathbf c)|\,|T_1(\mathbf c)|^{k-2}\\
 &\le\frac{q^3-q}{q^3}(2\sqrt q)^{k-1}
   =(1-q^{-2})\,2^{k-1}q^{(k-1)/2}.
 \end{aligned}
\]
Substituting these estimates gives
\[
 \begin{aligned}
 &M_k(\Fq,\mathbf b,3)\ge R-\binom{k}{2}R_{12}\\
 &\quad\ge q^{k-4}\!\left[
 q-\binom{k}{2}-(1-q^{-2})
   \left(2^kq^{(8-k)/2}+2^{k-1}\binom{k}{2}q^{(7-k)/2}\right)\right].
 \end{aligned}
\]
For fixed \(q\ge179\) and \(k\ge11\), we have
\[
 \begin{aligned}
 \frac{2^{k+1}q^{(7-k)/2}}{2^kq^{(8-k)/2}}
 &=\frac{2}{\sqrt q}<1,\\
 \frac{2^k\binom{k+1}{2}q^{(6-k)/2}}
      {2^{k-1}\binom{k}{2}q^{(7-k)/2}}
 &=\frac{2}{\sqrt q}\frac{k+1}{k-1}
 \le\frac{12}{5\sqrt q}<1.
 \end{aligned}
\]
Thus the sum in parentheses decreases with \(k\).

For \(k=11,12\), compare the sum with its value at \(k=11\).
Since \(q\ge179\) and \(\binom{k}{2}\le66\), we have
\[
 2^kq^{(8-k)/2}+2^{k-1}\binom{k}{2}q^{(7-k)/2}
 \le \frac{2^{11}}{179^{3/2}}+\frac{55\cdot2^{10}}{179^2}
 <4<179-66\le q-\binom{k}{2}.
\]
For \(k\ge13\), compare instead with \(k=13\) and use
\(\binom{13}{2}=78<q\). This gives
\[
 \begin{aligned}
 2^kq^{(8-k)/2}+2^{k-1}\binom{k}{2}q^{(7-k)/2}
 &\le\frac{2^{13}}{q^{5/2}}+\frac{78\cdot2^{12}}{q^3}\\
 &<\frac{2^{13}}{179^{5/2}}+\frac{2^{12}}{179^2}
 <1\le q-\binom{k}{2}.
 \end{aligned}
\]
Hence the displayed lower bound for \(M_k\) is positive in both ranges.

\smallskip
\noindent\textbf{Case (ii).}
\(\left\lceil (1+\sqrt{8q+1})/2\right\rceil\le k\le\lfloor q/2\rfloor\).
Here \(k(k-1)\ge2q\). Let \(\ell\coloneqq\lceil\sqrt{2q}\rceil\), so that
\(\ell\le k\le\lfloor q/2\rfloor\). We use the bound in
\zcref{lem:cycle-bound} that holds for all \(k\), with
\(A\coloneqq 2\sqrt q+(q-2\sqrt q)/p\).
If \(A+\ell+\lfloor q/2\rfloor-1<q\), then by
\zcref{lem:paired-ratio},
\[
 R_k(A)\le
 \left(\frac{A/q+(\ell-1)/(2q)}{1-(\ell-1)/(2q)}\right)^\ell.
\]
To check the condition and estimate the ratio, use \(p\ge5\) and
\(q\ge179\) to obtain
\[
 \frac Aq=\frac1p+\frac{2(1-1/p)}{\sqrt q}
 \le\frac15+\frac8{5\sqrt q}<\frac13,\qquad
 \frac{\ell-1}{q}<\sqrt{\frac2q}<\frac19.
\]
It follows that
\[
 \frac{A+\ell+\lfloor q/2\rfloor-1}{q}
 \le\frac Aq+\frac{\ell-1}{q}+\frac12
 <\frac13+\frac19+\frac12=\frac{17}{18}<1.
\]
Thus the bound applies and gives
\[
 R_k(A)<\left(\frac{1/3+1/18}{1-1/18}\right)^\ell
 =\left(\frac7{17}\right)^\ell .
\]
For \(\ell\ge19\), the ratio of consecutive values of
\(\frac{\ell^6}{8}(\frac{7}{17})^\ell\) is
\[
 \frac7{17}\left(\frac{\ell+1}{\ell}\right)^6
 \le \frac7{17}\left(\frac{20}{19}\right)^6<1.
\]
Thus this expression decreases with \(\ell\). Since \(q\le\ell^2/2\),
we have
\[
 (q^3-1)R_k(A)<\frac{\ell^6}{8}\left(\frac7{17}\right)^\ell
 \le \frac{19^6}{8}\left(\frac7{17}\right)^{19}<1.
\]
By equation~\eqref{eq:subset-fourier} and \zcref{lem:cycle-bound},
\[
 \begin{aligned}
 q^3 N_k(\Fq,\mathbf b,3)
 &\ge\binom qk-\sum_{\mathbf c\in\Fq^3\setminus\{\mathbf0\}}|H_k(\mathbf c)|\\
 &\ge\binom qk\bigl[1-(q^3-1)R_k(A)\bigr]>0.
 \end{aligned}
\]
Therefore \(M_k(\Fq,\mathbf b,3)=k!\,N_k(\Fq,\mathbf b,3)>0\).
\end{proof}

\begin{rk}\label{rk:sharp-three}
Neither \(q\ge19\) nor \(6\le k\le q-6\) in \zcref{3Fq}
can be weakened in general. Suppose that a \(k\)-subset \(I\subseteq\Fq\)
has \(p_1(I)=p_2(I)=p_3(I)=0\). By Newton's identities, the monic
polynomial \(f\coloneqq\prod_{x\in I}(X-x)\) has zero coefficients
at \(X^{k-1},X^{k-2},X^{k-3}\). Since \(f\mid X^q-X\), the
remainder of \(X^q\) modulo \(f\) is \(X\).

For \((q,k)=(17,6)\), we have \(f=X^6+aX^2+bX+c\) and
\[
 X^{17}=X^5(X^6)^2\equiv X^5(aX^2+bX+c)^2\pmod f.
\]
Reducing the right-hand side modulo \(f\) and comparing the
coefficients of \(X^5,X^4,X^3\) with those of \(X\) gives
\[
 c^2-a^3=0,\qquad -3a^2b=0,\qquad -3a(ac+b^2)=0.
\]
If \(a\ne0\), the last two equations give \(b=c=0\), contrary
to the first. Hence \(a=c=0\) and \(f=X(X^5+b)\).
This polynomial cannot have six distinct roots in \(\mathbb F_{17}\):
any quotient of two nonzero roots would be a fifth root of unity,
and \(5\nmid 16\).

For \((q,k)=(19,5)\), we have \(f=X^5+aX+b\) and
\[
 X^{19}=X^4(X^5)^3\equiv -X^4(aX+b)^3\pmod f.
\]
After reduction, the coefficient of \(X^4\) is \(-b^3\), so \(b=0\).
Then \(f=X(X^4+a)\) cannot have five distinct roots in
\(\mathbb F_{19}\), since \(4\nmid18\). Including the complement of
the \(k=5\) case over \(\mathbb F_{19}\), we obtain
\[
 N_6(\mathbb F_{17},(0,0,0),3)=0,\qquad
 N_5(\mathbb F_{19},(0,0,0),3)=N_{14}(\mathbb F_{19},(0,0,0),3)=0.
\]
\end{rk}

\section{Applications in coding theory}\label{sec:applications}

In this section, we apply \zcref{2Fq} and \zcref{3Fq} to several
classes of codes.

The Hamming distance \(d_H(u,v)\) is the number of coordinates in which
\(u\) and \(v\) differ. For a nonempty code \(\mathcal C\subseteq\Fq^n\),
the distance from \(u\in\Fq^n\) to \(\mathcal C\) and the covering radius
of \(\mathcal C\) are given by
\[
 d_H(u,\mathcal C)\coloneqq\min_{v\in\mathcal C}d_H(u,v),\qquad
 \rho(\mathcal C)\coloneqq\max_{u\in\Fq^n}d_H(u,\mathcal C).
\]
Every word is within this radius of some codeword, and no smaller radius
has this property. A word at distance \(\rho(\mathcal C)\) from
\(\mathcal C\) is called a deep hole.

For a Reed--Solomon code, a received word and a codeword agree precisely
at the evaluation points where the difference between the received word's
interpolation polynomial and the codeword's evaluation polynomial
vanishes~\cite{ChengMurray_2007,LiWan_2008}.

\subsection{Deep holes of TRS codes}

Let \(2\leq k<n\), let
\(\mathcal A\coloneqq \{\alpha_1,\ldots,\alpha_n\}\subseteq\Fq\), and let
\(\theta\in\Fq^*\).  Let
\[
 \mathcal S_{k,\theta}\coloneqq
 \left\{\sum_{i=0}^{k-2}f_ix^i+f_{k-1}(x^{k-1}+\theta x^k):
 f_0,\ldots,f_{k-1}\in\Fq\right\}
\]
and let
\[
 \operatorname{TRS}_k(\mathcal A,\theta)\coloneqq
 \{(f(\alpha_1),\ldots,f(\alpha_n)):f\in\mathcal S_{k,\theta}\}.
\]
For \(m\geq2\), we define
\[
 c_{m,\theta}(\alpha)\coloneqq
 (1,\alpha,\ldots,\alpha^{m-2},
   \alpha^{m-1}-\theta\alpha^m)^{\mathrm T},
 \qquad
 c_m(\infty)\coloneqq (0,\ldots,0,1)^{\mathrm T}.
\]
The sign is important: a generator matrix is
\[
 \bigl(c_{k,-\theta}(\alpha_1),\ldots,c_{k,-\theta}(\alpha_n)\bigr).
\]
For the full evaluation set \(\mathcal A=\Fq\), assume \(k\leq q-2\)
and let \(r\coloneqq q-k\). In any ordering
\(\Fq=\{\alpha_1,\ldots,\alpha_q\}\), a parity-check matrix is
\[
 H\coloneqq \bigl(c_{r,\theta}(\alpha_1),\ldots,
         c_{r,\theta}(\alpha_q)\bigr).
\]
We use the following full-length syndrome criterion.

\begin{prop}[{\cite[Proposition 8]{Fang_2025}}]\label{prop:trs-syndrome}
A word \(u\in\Fq^q\) is a deep hole of
\(\operatorname{TRS}_k(\Fq,\theta)\) if and only if, for every set of
distinct \(\alpha_1,\ldots,\alpha_{r-1}\in\Fq\), the vectors
\[
 c_{r,\theta}(\alpha_1),\ldots,c_{r,\theta}(\alpha_{r-1}),Hu^{\mathrm T}
\]
are linearly independent over \(\Fq\).
\end{prop}

For odd \(q\) and \(4\le r\le(q+8)/4\), Fang, Xu, and Zhu ruled out deep
holes with syndrome \((0,\ldots,0,1,\lambda)^{\mathrm T}\) for every
\(\lambda\in\Fq\) \cite[Lemma~6]{Fang_2025}. By scaling, the same
exclusion holds for syndromes \((0,\ldots,0,\beta,\lambda)^{\mathrm T}\)
with \(\beta\ne0\). Using \zcref{2Fq}, we extend this exclusion to
\(5\le r\le q-3\) for \(q\ge13\) and \(p\ge5\).

\begin{thm}\label{thm:trs-application}
Let \(q\geq13\), \(\operatorname{char}(\Fq)\geq5\),
\(\theta\in\Fq^*\), and \(3\leq k\leq q-5\).  Let \(r=q-k\), and let
\(H\) be the full-length parity-check matrix above. For \(u\in\Fq^q\), let
\[
 w\coloneqq Hu^{\mathrm T}=(w_0,\ldots,w_{r-1})^{\mathrm T},\qquad
 w'\coloneqq (w_0,\ldots,w_{r-2})^{\mathrm T}.
\]
If \(w'\in\operatorname{Span}(c_{r-1}(\infty))\setminus\{0\}\), then
\(u\) is not a deep hole. Consequently, if
\[
 f(x)=ax^{k+1}+bx^k+g_{k,\theta}(x),
 \qquad a\in\Fq^*,\quad b\in\Fq,\quad
 g_{k,\theta}\in\mathcal S_{k,\theta},
\]
then its full-length evaluation vector \(u_f\) is not a deep hole of
\(\operatorname{TRS}_k(\Fq,\theta)\).
\end{thm}
\begin{proof}
We have \(4\leq r-1\leq q-4\). By hypothesis,
\(w'=\beta c_{r-1}(\infty)\) for some \(\beta\neq0\), so
\(w=(0,\ldots,0,\beta,w_{r-1})^{\mathrm T}\).  For distinct
\(\alpha_1,\ldots,\alpha_{r-1}\), direct expansion gives
\begin{align*}
 &\det\bigl(c_{r,\theta}(\alpha_1),\ldots,
 c_{r,\theta}(\alpha_{r-1}),w\bigr)\\
 &\quad=\prod_{1\leq i<j\leq r-1}(\alpha_j-\alpha_i)
 \left[w_{r-1}-\beta\sigma_1(R)
 +\beta\theta\bigl(\sigma_1(R)^2-\sigma_2(R)\bigr)\right],
\end{align*}
where \(R\coloneqq \{\alpha_1,\ldots,\alpha_{r-1}\}\).  By \zcref{2Fq}, choose
\(R\) with
\[
 \sigma_1(R)=0,\qquad
 \sigma_2(R)=\frac{w_{r-1}}{\beta\theta}.
\]
The bracket then vanishes. The vectors in \zcref{prop:trs-syndrome} are
dependent, so \(u\) is not a deep hole.

The syndrome computation in the same convention is
\[
 Hu_f^{\mathrm T}=(0,\ldots,0,-a,-b)^{\mathrm T}.
\]
Thus \(w'=-a c_{r-1}(\infty)\neq0\), and the first assertion applies.
\end{proof}

\begin{rk}
	Following \cite[Theorem 5]{Fang_2025}, a standard deep hole is one whose generating polynomial has the form \(a x^k+f_{k,\theta}(x)\) with \(a\in\Fq^*\) and \(f_{k,\theta}\in\mathcal S_{k,\theta}\). In \cite[Conjecture 2]{Fang_2025}, it is conjectured that for \(2\leq k\leq q-4\), all deep holes of \(\mathrm{TRS}_k(\Fq,\theta)\) are standard. The above theorem gives a partial answer to this conjecture.
\end{rk}

\subsection{Deep holes of ESGRS codes}\label{subsec:esgrs}

Let \(3\leq k\leq n-2\leq q-2\), let
\(\mathcal A\coloneqq \{a_1,\ldots,a_n\}\subseteq\Fq\), and let
\(\mathbf v=(v_1,\ldots,v_n)\in(\Fq^*)^n\).  Let
\[
 \mathcal V_k\coloneqq \left\{\sum_{i=0}^{k-2}f_ix^i+f_kx^k:
 f_0,\ldots,f_{k-2},f_k\in\Fq\right\}.
\]
The ESGRS code \cite{Li_2025,Li2026,Seroussi_1986} is
\[
 \mathcal C_k(\mathcal A,\mathbf v,\infty)
 \coloneqq \{(v_1f(a_1),\ldots,v_nf(a_n),f_k):f\in\mathcal V_k\}.
\]
Its \(k\times(n+1)\) generator matrix is
\[
 \begin{pmatrix}
 v_1&\cdots&v_n&0\\
 v_1a_1&\cdots&v_na_n&0\\
 \vdots&&\vdots&\vdots\\
 v_1a_1^{k-2}&\cdots&v_na_n^{k-2}&0\\
 v_1a_1^k&\cdots&v_na_n^k&1
 \end{pmatrix}.
\]

\begin{thm}[{\cite[Theorem 18]{Li2026}}]\label{thm:esgrs-source}
Let
\[
 \mathbf g\coloneqq (g(a_1),\ldots,g(a_n),u_{n+1})\in\Fq^{n+1},
\]
where
\[
 g(x)\coloneqq g_{k+1}x^{k+1}+g_{k-1}x^{k-1}+f(x),
\]
with \(g_{k+1}\in\Fq^*\), \(g_{k-1},u_{n+1}\in\Fq\), and
\(f\in\mathcal V_k\).  For \(v_{n+1}\in\Fq\), let
\(\beta\coloneqq u_{n+1}v_{n+1}-f_k\).  Then
\((\mathbf v,v_{n+1})\star\mathbf g\) is a deep hole of
\(\mathcal C_k(\mathcal A,\mathbf v,\infty)\) if and only if
\begin{align*}
 g_{k-1}\notin{}&
 \left\{g_{k+1}\bigl(\sigma_2(S_k)-\sigma_1(S_k)^2\bigr)
       +\beta\sigma_1(S_k):
       S_k\subseteq\mathcal A,\ |S_k|=k\right\}\\
 &{}\cup
 \left\{g_{k+1}\sigma_2(S_{k+1}):
       S_{k+1}\subseteq\mathcal A,\ |S_{k+1}|=k+1\right\}.
\end{align*}
\end{thm}

Li, Lu, Ling, and Lam use this criterion to give \(q>\binom{n+1}{k+1}\)
as a sufficient condition for the existence of deep holes of this form
on an \(n\)-element evaluation set~\cite[Remark~4]{Li2026}; for the full
evaluation set \(\Fq\), we combine their criterion with \zcref{2Fq} to
rule out deep holes of this form in the range below.

\begin{cor}\label{cor:esgrs}
Let \(q\geq17\), \(\operatorname{char}(\Fq)\geq5\), and let
\(\mathcal A=\Fq\), and let \(\mathbf v\in(\Fq^*)^q\).  For every
\(3\leq k\leq q-4\) and every choice of the parameters in
\zcref{thm:esgrs-source}, the word
\((\mathbf v,v_{q+1})\star\mathbf g\) is not a deep hole of
\(\mathcal C_k(\Fq,\mathbf v,\infty)\).
\end{cor}
\begin{proof}
Let \(\lambda\in\Fq\).  If \(3\leq k\leq q-5\), then
\(4\leq k+1\leq q-4\).  By \zcref{2Fq}, there is a \((k+1)\)-subset
\(S_{k+1}\subseteq\Fq\) with
\(\sigma_2(S_{k+1})=g_{k+1}^{-1}\lambda\).  Hence the second set in
\zcref{thm:esgrs-source} equals \(\Fq\).

If \(k=q-4\), use \zcref{2Fq} to choose a \(k\)-subset \(S_k\) with
\[
 \sigma_1(S_k)=0,\qquad
 \sigma_2(S_k)=g_{k+1}^{-1}\lambda.
\]
Then
\[
 g_{k+1}\bigl(\sigma_2(S_k)-\sigma_1(S_k)^2\bigr)
 +\beta\sigma_1(S_k)=\lambda.
\]
Thus the first set equals \(\Fq\) in the remaining case. In either case, the
forbidden union is all of \(\Fq\), proving the claim.
\end{proof}

\subsection{MDS and AMDS properties of TGRS codes}\label{subsec:tgrs}

Let \(N>k\), let
\(\boldsymbol\alpha=(\alpha_1,\ldots,\alpha_N)\) have pairwise distinct
coordinates, let \(\mathbf v\in(\Fq^*)^N\), and let
\(0\leq\ell\leq k-1\).  For \((\lambda,\eta)\neq(0,0)\), let
\begin{align*}
 \mathcal V^{(1)}_{k,\ell}(\lambda,\eta)
 &\coloneqq \operatorname{Span}_{\Fq}\bigl(
 \{x^i:0\leq i\leq k-1,\ i\neq\ell\}
 \cup\{\lambda x^\ell+\eta x^k\}\bigr),\\
 \mathcal V^{(2)}_{k,\ell}(\lambda,\eta)
 &\coloneqq \operatorname{Span}_{\Fq}\bigl(
 \{x^i:0\leq i\leq k-1,\ i\neq\ell\}
 \cup\{\lambda x^\ell+\eta x^{-1}\}\bigr).
\end{align*}
The second space is used only when every \(\alpha_i\neq0\). We define
\[
 \operatorname{TGRS}_{k,j}(\boldsymbol\alpha,\mathbf v,
 \ell,\eta,\lambda)
 \coloneqq \{(v_1f(\alpha_1),\ldots,v_Nf(\alpha_N)):
 f\in\mathcal V^{(j)}_{k,\ell}(\lambda,\eta)\},
 \quad j=1,2.
\]
These spaces have dimension \(k\). The condition \(N>k\) makes evaluation
injective (after multiplying by \(x\) for the second type), so the codes also
have dimension \(k\). Each is a subcode, up to a nonzero coordinate scaling
in the second case, of a \(\operatorname{GRS}_{k+1}\) code. Consequently, its
minimum distance is either \(N-k+1\) or \(N-k\), so it is either MDS or AMDS,
	as observed in \cite[Remark 3.1]{Wang_2025}.

For a subset \(I\subseteq\Fq\) with \(|I|=d\), let
\[
 P_I(x)\coloneqq\prod_{a\in I}(x-a)=x^d+\sum_{j=0}^{d-1}c_j(I)x^j.
\]
Here \(c_d(I)=1\), and \(c_j(I)=(-1)^{d-j}\sigma_{d-j}(I)\) for \(0\le j<d\).

For \(k\ge2\) and \(\lambda\eta\ne0\), the MDS conditions for the first and second types
follow from the criteria of Beelen, Puchinger, and Rosenkilde~\cite[Lemma~15]{Beelen_2017}
and Zhang, Zhou, and Tang~\cite[Theorem~3]{ZhangZhouTang_2022}, respectively.
We write both conditions in terms of the coefficients of \(P_I(x)\)
to apply the moment subset-sum results in the corollaries below.

\begin{thm}[MDS criteria]\label{thm:tgrs-mds}
Let \(I\) range over the \(k\)-subsets of the evaluation set. Then:
\begin{enumerate}[label=(\arabic*)]
 \item \(\operatorname{TGRS}_{k,1}\) is MDS if and only if
 \[
  \eta c_\ell(I)\neq\lambda
 \]
 for every such \(I\).
 \item If the evaluation points are nonzero,
 \(\operatorname{TGRS}_{k,2}\) is MDS if and only if
 \[
  \eta c_{\ell+1}(I)\neq\lambda c_0(I)
 \]
 for every such \(I\).
\end{enumerate}
\end{thm}
\begin{proof}
A dimension-\(k\) evaluation code is non-MDS exactly when a nonzero function
in its defining space vanishes at \(k\) evaluation points.

For the first type, a polynomial in \(\mathcal V^{(1)}_{k,\ell}\) has degree
at most \(k\), and its coefficients \(h_\ell,h_k\) satisfy
\(\eta h_\ell=\lambda h_k\).  If it vanishes on a \(k\)-subset \(I\), it is
a nonzero scalar multiple of \(P_I\). Such a multiple belongs to the space
exactly when \(\eta c_\ell(I)=\lambda\). This proves the first criterion.

For the second type, let \(h(x)\coloneqq xf(x)\).  Because all evaluation points are
nonzero, \(f\) and \(h\) have the same zeros there.  The polynomial \(h\) has
degree at most \(k\), and its constant and \((\ell+1)\)-st coefficients
satisfy \(\eta h_{\ell+1}=\lambda h_0\).  Thus \(h\) is a scalar multiple of
\(P_I\) exactly when
\(\eta c_{\ell+1}(I)=\lambda c_0(I)\), proving the second criterion.
\end{proof}

\begin{cor}[First type]\label{cor:tgrs-first}
Let \(q\geq19\), \(\operatorname{char}(\Fq)\geq5\), and
\(6\leq k\leq q-6\).  Let \(\boldsymbol\alpha\) be an ordering of \(\Fq\)
and \(\mathbf v\in(\Fq^*)^q\).  If \(\eta\in\Fq^*\), \(\lambda\in\Fq\),
and \(\ell\in\{k-1,k-2,k-3\}\), then
\(\operatorname{TGRS}_{k,1}(\boldsymbol\alpha,\mathbf v,
\ell,\eta,\lambda)\) is AMDS.
\end{cor}
\begin{proof}
Let \(j\coloneqq k-\ell\in\{1,2,3\}\).  By \zcref{3Fq}, there is a
\(k\)-subset \(I\subseteq\Fq\) with
\[
 \sigma_j(I)=(-1)^j\eta^{-1}\lambda.
\]
Since \(c_\ell(I)=(-1)^j\sigma_j(I)=\eta^{-1}\lambda\), the first criterion in
\zcref{thm:tgrs-mds} fails.  The code is therefore non-MDS and, by the
distance dichotomy above, AMDS.
\end{proof}

\begin{cor}[Second type]\label{cor:tgrs-second}
Under the same field and \(k\) assumptions, let \(\boldsymbol\alpha\) be an
ordering of \(\Fq^*\), let \(\mathbf v\in(\Fq^*)^{q-1}\), and fix
\(\eta\in\Fq^*\), \(\lambda\in\Fq\), and
\(\ell\in\{0,1,2\}\).  At least one of
\[
 \operatorname{TGRS}_{k,2}(\boldsymbol\alpha,\mathbf v,
 \ell,\eta,\lambda),\qquad
 \operatorname{TGRS}_{k-1,2}(\boldsymbol\alpha,\mathbf v,
 \ell,\eta,\lambda)
\]
is AMDS.
\end{cor}
\begin{proof}
By \zcref{3Fq}, choose a \(k\)-subset \(J\subseteq\Fq\) with
\[
 \sigma_{\ell+1}(J)=(-1)^{\ell+1}\eta^{-1}\lambda.
\]
Let \(I\coloneqq\{x^{-1}:x\in J,\ x\ne0\}\). Then \(|I|=k\) if \(0\notin J\)
and \(|I|=k-1\) otherwise. Since deleting zero does not change any
elementary symmetric function of positive degree, we have
\[
 \frac{c_{\ell+1}(I)}{c_0(I)}
 =(-1)^{\ell+1}\sigma_{\ell+1}(I^{-1})
 =\eta^{-1}\lambda.
\]
Thus the second MDS criterion fails for the code of dimension \(|I|\). That
code is AMDS.
\end{proof}

\subsection{Deep holes of a class of TGRS codes}

With the notation in Section~\ref{subsec:tgrs}, let
$\boldsymbol\alpha$ be an ordering of $\Fq$ and
$\mathbf 1\coloneqq (1,\ldots,1)\in(\Fq^*)^q$. Let
\[
 \mathcal C(\Fq,k)\coloneqq
 \operatorname{TGRS}_{k,1}
 (\boldsymbol\alpha,\mathbf 1,k-1,1,0).
\]
By the definition of \(\mathcal V_k\) in Section~\ref{subsec:esgrs}, we have
\[
 \mathcal V^{(1)}_{k,k-1}(0,1)
 =\operatorname{Span}_{\Fq}\{1,x,\ldots,x^{k-2},x^k\}=\mathcal V_k,
\]
and hence
\[
 \mathcal C(\Fq,k)
 =\{(f(\alpha))_{\alpha\in\Fq}:f\in\mathcal V_k\}.
\]
This is the code \(\mathcal C(D,k)\) considered by Cheng, Wu, and Zhou
\cite{ChengWuZhou_2027} with \(D=\Fq\). For \(f\in\Fq[x]\), let
\(u_f\coloneqq (f(\alpha))_{\alpha\in\Fq}\). For \(D=\Fq\), their
characterization of deep holes can be stated as follows.

\begin{prop}[{\cite[Theorem 2.4]{ChengWuZhou_2027}}]
\label{prop:nonrs-deep-hole}
Let \(3\leq k\leq q-3\), and let \(G\) be a generator matrix of
\(\mathcal C(\Fq,k)\).  A word \(u\in\Fq^q\) is a deep hole of
\(\mathcal C(\Fq,k)\) if and only if
\(
 \begin{pmatrix}G\\ u\end{pmatrix}
\)
generates an \([q,k+1]\)-MDS code.
\end{prop}

For odd \(q\), Cheng, Wu, and Zhou~\cite{ChengWuZhou_2027} classified all
deep holes of \(\mathcal C(\Fq,k)\) for \((q+1)/2\le k\le q-1\).
They also considered the case \(f=x^{k+1}\)~\cite[Proposition~2.8]{ChengWuZhou_2027}.
Using \zcref{2Fq} and \zcref{3Fq}, we rule out deep holes represented by
arbitrary polynomials of degrees \(k+1\) and \(k+2\) in the ranges below,
which include dimensions \(k<(q+1)/2\).

\begin{cor}\label{cor:nonrs-first}
Assume \(\operatorname{char}(\Fq)\geq5\). The evaluation word \(u_f\)
is not a deep hole of \(\mathcal C(\Fq,k)\) in either of the following cases:
\begin{enumerate}[label=(\roman*)]
\item \(\deg f=k+1\), \(q\geq13\), and \(3\leq k\leq q-5\);
\item \(\deg f=k+2\), \(q\geq19\), and \(5\leq k\leq q-7\).
\end{enumerate}
\end{cor}
\begin{proof}
Let \(d\coloneqq \deg f\), and let \(a\) be the leading coefficient of \(f\).
For a \((k+1)\)-subset \(I\subseteq\Fq\), let
\[
 h(X)\coloneqq f(X)-aX^{d-k-1}P_I(X).
\]
To obtain \(\deg h\leq k-2\), it suffices to choose \(I\) such that
the coefficients of \(X^{d-1},\ldots,X^{k-1}\) in \(f/a\) and
\(X^{d-k-1}P_I(X)\) coincide. If \(d=k+1\), this amounts to
prescribing \(\sigma_1(I)\) and \(\sigma_2(I)\). Since
\(4\leq k+1\leq q-4\), such a subset exists by \zcref{2Fq}.
If \(d=k+2\), we need to prescribe \(\sigma_1(I),\sigma_2(I)\) and
\(\sigma_3(I)\). Since \(6\leq k+1\leq q-6\), the assertion follows
from Newton's identities and \zcref{3Fq}.

In both cases, \(h\in\mathcal V_k\) and \(h(\alpha)=f(\alpha)\)
for all \(\alpha\in I\). Subtracting \(u_h\) from the last row of
the augmented generator matrix, we see that the minor corresponding
to \(I\) is zero. Hence \(u_f\) is not a deep hole of
\(\mathcal C(\Fq,k)\) by \zcref{prop:nonrs-deep-hole}.
\end{proof}

\subsection{Generalized Roth--Lempel codes}

Let \(\boldsymbol\alpha\in\Fq^n\) have distinct coordinates, and let
\(\mathbf v\in(\Fq^*)^n\).  Let
\[
 G_m\coloneqq \begin{pmatrix}
 v_1&\cdots&v_n\\
 v_1\alpha_1&\cdots&v_n\alpha_n\\
 \vdots&&\vdots\\
 v_1\alpha_1^{m-1}&\cdots&v_n\alpha_n^{m-1}
 \end{pmatrix}.
\]
For a nonsingular \(s\times s\) matrix \(A_s\) and
\(s\leq m\leq n\), let the generalized Roth--Lempel code
\(\GRL_m(\boldsymbol\alpha,\mathbf v,A_s)\) be defined by the generator matrix
\[
 \left(
 G_m\ \middle|\
 \begin{matrix}O_{(m-s)\times s}\\ A_s\end{matrix}
 \right).
\]

We need the following necessary condition from \cite[Theorem 3.3]{GRL_2025}.
Let \(A_3=(\mathbf c_1,\mathbf c_2,\mathbf c_3)\).  If the
\([n+3,k+2]\) code \(\GRL_{k+2}\) is MDS, then
\[
 \det(\mathbf c_i,\mathbf c_j,\mathbf b_I)\neq0
 \quad(i\neq j),
 \qquad
 \mathbf b_I\coloneqq (1,\sigma_1(I),\sigma_1(I)^2-\sigma_2(I))^{\mathrm T}
\]
for every \(k\)-subset \(I\) of the evaluation set.

\begin{cor}\label{cor:grl}
Let \(q\geq17\), \(\operatorname{char}(\Fq)\geq5\), and
\(4\leq k\leq q-4\).  Let \(\boldsymbol\alpha\) order \(\Fq\), let
\(\mathbf v\in(\Fq^*)^q\), and let \(A_3\) be nonsingular.  Then
\(\GRL_{k+2}(\boldsymbol\alpha,\mathbf v,A_3)\) is not MDS.
\end{cor}
\begin{proof}
Since the first row of \(A_3\) is nonzero, some column \(\mathbf c_i\) has
nonzero first coordinate. Choose \(j\neq i\). A nonzero scalar multiple
of \(\mathbf c_i\) has the form \((1,u,t)^{\mathrm T}\). By \zcref{2Fq},
there is a \(k\)-subset \(I\subseteq\Fq\) with
\[
 \sigma_1(I)=u,
 \qquad \sigma_2(I)=u^2-t.
\]
Then \(\mathbf b_I=(1,u,t)^{\mathrm T}\) belongs to
\(\operatorname{Span}(\mathbf c_i,\mathbf c_j)\), so
\(\det(\mathbf c_i,\mathbf c_j,\mathbf b_I)=0\).  This contradicts the
necessary MDS condition.
\end{proof}

\section{Conclusion}

For \(p\geq5\) and \(m\in\{2,3\}\), we proved that every target vector
for the first \(m\) power sums is realized by a \(k\)-subset of \(\Fq\)
throughout \(2m\leq k\leq q-2m\), provided that \(q\geq13\) for \(m=2\)
and \(q\geq19\) for \(m=3\). The field-size and subset-size bounds are
sharp in the sense of Remarks~\ref{rk:sharp-two} and~\ref{rk:sharp-three}.
The proof uses exhaustive enumeration at \(q=13\) for \(m=2\) and exact
computation for \(19\leq q\leq178\) for \(m=3\), as in \eqref{eq:mc}.

By Newton's identities, the moment results also guarantee subsets
with prescribed elementary symmetric functions. We use these subsets
in Section~\ref{sec:applications} to rule out deep holes of specified
forms for several classes of evaluation codes, to establish the AMDS
property for certain twisted generalized Reed--Solomon codes, and
to show that certain generalized Roth--Lempel codes are not MDS.

It would be interesting to determine the compatible moment vectors in
characteristics \(2\) and \(3\) and to study the corresponding problems
for higher moments and for proper subsets of \(\Fq\).

Let \(p\geq11\) be prime. What is the largest \(n\geq8\) for which
there exists a set \(D\subseteq\mathbb F_p\) with \(|D|=n\) such that,
for strictly more than half of the integers \(4\leq k\leq n-4\),
\(N_k(D,\mathbf b,2)=0\) for some \(\mathbf b\in\mathbb F_p^2\)?


\end{document}